\documentclass[nofootinbib,nobibnotes,groupaddress,preprintnumbers,aps,prl,twocolumn]{revtex4}
\usepackage{tipa}
\usepackage{color}
\usepackage{bm,epsfig,mathrsfs,amsmath,amssymb,graphicx,subfigure,overpic}
\usepackage{graphicx}
\usepackage{dcolumn}
\usepackage{bm,ulem}

\usepackage{chngcntr}
\usepackage{float} 
\usepackage{booktabs}%
\newcommand{\PreserveBackslash}[1]{\let\temp=\\#1\let\\=\temp}
\newcolumntype{C}[1]{>{\PreserveBackslash\centering}p{#1}}
\newcolumntype{R}[1]{>{\PreserveBackslash\raggedleft}p{#1}}
\newcolumntype{L}[1]{>{\PreserveBackslash\raggedright}p{#1}}
\usepackage[colorlinks,citecolor=blue,linkcolor=red]{hyperref}
\usepackage[toc,title,titletoc,header]{appendix}

\date{\today}
\begin{document}
\title{Breaking Thermodynamic Bounds by a Blind Demon }
\author{Yang Xiao$^{1}$}
\author{Jin Wang$^{2}$}\email{jin.wang.1@stonybrook.edu}
\affiliation{ $^1\,$College of Physics, Jilin University, Changchun 130022, China\\ $^2\,$ Department of Chemistry and Department of Physics and Astronomy, State University of New York at Stony Brook, Stony Brook, New York 11794, USA}

\begin{abstract} 
Maxwell's demon  relies on precise measurements, while microscopic heat engines are fundamentally constrained by thermal exponential suppression.  To overcome both bottlenecks, we propose a two-level Otto information engine driven by a blind demon who acquires zero information from system and a thermal reservoir. By replacing the thermal bath with this blind demon  decouples the system's energy gap from its occupation probability. Consequently, both output work and efficiency of the information engine increase monotonically with energy gap, entirely bypassing intrinsic thermodynamic bounds. 
\end{abstract}
\maketitle
\date{\today}

\textit{Introduction}.
Maxwell's demon can extract useful work from a single thermal reservoir \cite{Maxwell1871,TM60,Vedral09,Szilard1929,sagawa10,Sagawa15,GP20,CE17,CE18,Lutz23,Sag14,SS20,KC17,JV15,Jar23,BJ08,Sag10,GP18,JV14,MD16,NC17,Jar13,DA24,TK22,Ueda18,Sagawa11,Sagawa20}, by exploiting measurement and feedback control on the  states of a system, which seemly violate the second law of the thermodynamics \cite{Maxwell1871,TM60,Vedral09}. This paradox was resolved by Landauer's principle \cite{Landauer61,YJ14,Berut2012}, which points out that the erasure of the demon's memory incurs a minimum energetic cost proportional to the mutual information $I$ (e.g., $k_B T I$). Since then, Maxwell's demon has evolved into the quintessential thought experiment bridging information theory and non-equilibrium thermodynamics \cite{Sagawa08,sagawa10,sagawa12,Zeng21,Pott18,sagawa22,Pott24,Sagawa15}. In recent years, spurred by rapid advancements in experimental techniques, the  demon has been experimentally realized by Brownian systems \cite{BJ08, Sag10, GP18, YJ14}, electronic systems\cite{JV15, JV14, Sag14, KC17},  photonics \cite{MD16},  superconducting circuits  \cite{NC17}, and living system \cite{Tu08,tu12,PM12,JS14, Ito15,HD24,GT16,IL10}. In these conventional paradigms, precise measurement  is regarded as a  prerequisite for the operation of the  demon \cite{TK22, Sag14, Sei12, Sagawa20, JH14, JH2214, PS14, KV25, AT22,  LC24, JD24}, which limits the robustness against  noisy environments and amplifies the cost of experimental implementations. This overarching limitation naturally prompts a critical question: is precise measurement truly indispensable?

Concurrently,  microscopic heat engines \cite{HT07,Lutz14,kosloff06,Xiao23,RJ19,JK17,Fei22,Seifert12},  operating at  the micro or nanoscale system and converting heat into mechanical work via coupling to hot and cold reservoirs, have also their own fundamental bottlenecks. Their extractable work is strictly bounded by the maximum heat absorbed from the hot reservoir, an upper limit governed by the thermal equilibrium internal energy that the working system can attain at a given temperature. Because Gibbs distributions obey Boltzmann statistics, the occupation probability $p_n=\exp(-\beta E_n)/\sum_n \exp(-\beta E_n)$ of the n-th energy level  undergoes a severe exponential suppression of the energy  level $E_n$ with the fixed inverse temperature $\beta$. Consequently, the internal energy $U=\sum_n p_n E_n$ of the working system is a finite value at any finite temperature, effectively locking the upper bounds of  the output work and  efficiency. How to  break this thermal deadlock has emerged as a central challenge in the field.

To address these challenges, we construct a two-level Otto information engine (OIE). In this OIE, we replace  the conventional thermal reservoir with the demon’s measurement and feedback control, thereby achieving decoupling of the energy gap from the probability distribution.  Within this mechanism, we demonstrate that when the demon is entirely blind where the demon obtain zero mutual information, the OIE’s output work  and efficiency increase linearly with the energy gap, effectively bypassing the intrinsic thermodynamic limits of standard heat engines. 

\begin{figure*}
\centering
\begin{overpic}[width=17cm]{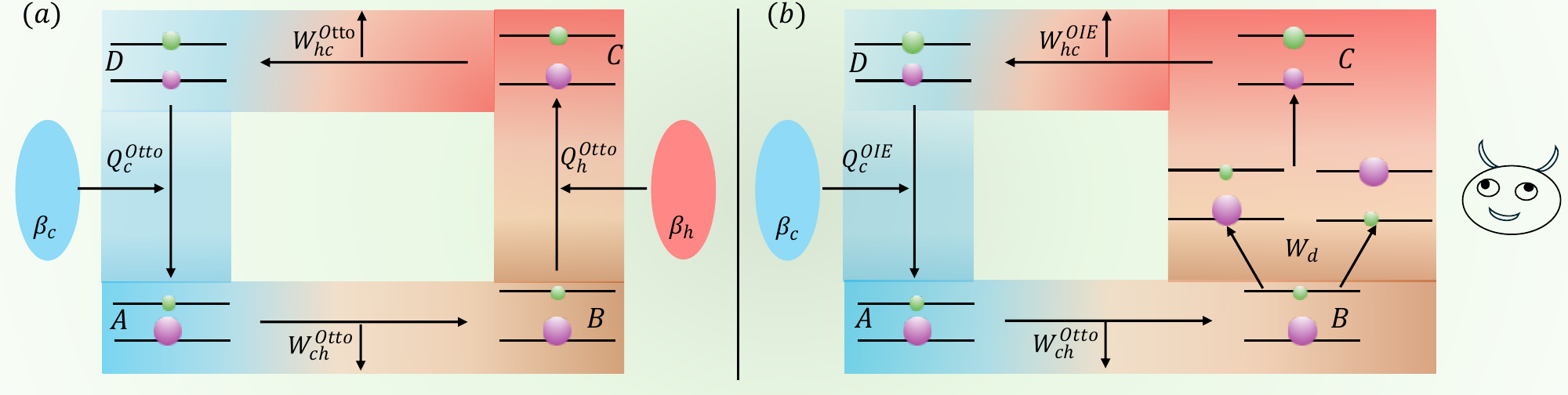}
\put(74,8){\scalebox{1}{$y=g$}}
\put(87,8){\scalebox{1}{$y=e$}}
\end{overpic}
    \caption{The schematic diagrams of the standard Otto heat engine (a) and the Otto information engine (b). The pink balls and the green balls represent the probabilities of the system occupying the ground and excited states, respectively.
   }
    \label{model}
\end{figure*}

\textit{The standard Otto engine}. The standard Otto engine consists of two adiabatic strokes ($A \to B$ and $C \to D$) and two isochoric strokes ($B \to C$ and $D \to A$), as shown in Fig. \ref{model}(a). Here,
 the working substance is a two-level system with energy levels $E$ and $0$. When the system reaches a Gibbs state with a reservoir at inverse temperature $\beta$, the occupation probabilities of the excited and ground states are $p_e = 1/(1+e^{\beta E})$ and $p_g = 1 - p_e$, respectively. The detail cycle is as follows:

(i) Adiabatic compression $A \to B$: Initially, the system is in thermal equilibrium with a cold bath at inverse temperature $\beta_c$, with an excited state probability $p_c^e$. Then, the system energy gap is changed adiabatically from $E_c$ to $E_h$. Since there is no heat exchange during this stroke, the work done by the system equals the change in its internal energy: $W_{ch}^{Otto} = p_c^e(E_c - E_h)$.

(ii) Isochoric heating $B \to C$: The system interacts weakly with a hot reservoir at inverse temperature $\beta_h$ with the fixed energy gap  $E_h$ and reaches a new thermal state with an excited state probability $p_h^e$. Since no work is done, the heat absorbed from the hot reservoir is 
\begin{equation}\label{qho}
  Q_h^{Otto} = E_h(p_h^e - p_c^e).  
\end{equation}

To ensure that the engine absorbs positive heat, the relation $p_h^e > p_c^e$ is required. However, based on the definition of $p_h^e$, it decays exponentially as $E_h$ increases, and  in the regime $E_h>\beta_c E_c/\beta_h$,  it can drop below $p_c^e$, leading to $Q_h < 0$. Therefore, the valid regime for $E_h$ is only $E_c<E_h<\beta_c E_c/\beta_h$. We refer to this phenomenon as the competition between the energy gap and the occupation probability. Because $p_h^e<1/2$, the heat input from the hot reservoir is also limited.

(iii) Adiabatic expansion $C \to D$: The system is thermally isolated again, and the energy gap is modulate back to the initial value $E_c$. During the stroke, due to the state distribution remaining  constant and the zero heat exchange,   the work done by the system  equals to the change of the internal energy $W_{hc}^{Otto} = p_h^e(E_c - E_h)$.

(iv) Isochoric cooling $D \to A$: The system energy gap is fixed at $E_c$ while the system interacts with the cold bath until it returns to its initial state, completing the cycle. During this process, the heat absorbed by the system from the cold reservoir is $Q_c^{Otto}=E_c(p_c^e-p_h^e)$.

After completing one cycle, the total work done by the system is 
\begin{equation}\label{wo}
  W_{tot}^{Otto} = W_{ch}^{Otto} + W_{hc}^{Otto} = (p_h^e - p_c^e)(E_h - E_c).  
\end{equation} 
Because $W_{tot}^{Otto}<Q_h^{Otto}$, the total work $W_{tot}^{Otto}$ is also restricted by the the competition between the energy gap and the occupation probability.

Specifically, when the temperature of   the hot reservoir is finite, the output work of the Otto engine is a finite value. The  mathematical reason is as follows:
 The work $W_{tot}^{Otto}$ satisfies the relation $W_{tot}^{Otto}<Q_h^{Otto}<U_h=E_hp_h^e$. Here $U_h$ is the internal energy of the  system at point $C$.
By taking the derivative of the work $U_h$ with respect to $E_h$, we have $U_h^{'}=[1+\exp(\beta_h E_h)(1-\beta_h E_h )]/[1+\exp(\beta_h E_h)]^2$. When $U_h^{'}=0$, the relation $U_h=E_h p_h^e=T_h/\exp(\beta_h E_h)<T_h$ is satisfied. 
Therefore, at finite temperatures, the work output is inherently limited. 

The efficiency of the Otto heat engine is defined as the output work divided by the absorbed heat:

\begin{equation}\label{effO}
\eta_{Otto} = \frac{W_{tot}^{Otto}}{Q_h^{Otto}} = 1 - \frac{E_c}{E_h}.
\end{equation}
Because $E_c<E_h<\beta_c E_c/\beta_h$, we have $E_c / E_h > \beta_h / \beta_c$. Therefore, at finite temperatures, the efficiency of the Otto engine is strictly bounded by the Carnot efficiency
$\eta_{Otto} <\eta_C=1 - \beta_h/\beta_c$.

\textit{The Otto information engine}.
The Otto information engine (OIE) also consists of two adiabatic strokes and two isochoric strokes. The adiabatic processes and the isochoric cooling process are identical to those of the standard Otto engine. However, the isochoric heating process is replaced by a Maxwell's demon's measurement and feedback control, as shown in Fig. \ref{model}(b) . The specific cycle is as follows:

The adiabatic compression process of the OIE is the same as that of the standard Otto engine, and the work done during this step is also $W_{ch}^{Otto} = p_c^e(E_h - E_c)$. Following the adiabatic compression, a Maxwell's demon is introduced  to perform measurement and feedback on the system's state, replacing the standard isochoric heating process.

The demon's measurement and feedback protocol operates as follows. At the  point $B$, the demon performs a measurement on the system state $x_B$, 
yielding a measurement outcome $y$ with a measurement error $p(y\neq x_B|x_B)=\epsilon$. Here, $x_B=x_A$ with $x_A=e,g$ being the system state at point $A$.
Then, the measurement error is restricted to $\epsilon \in [0, 0.5]$ without loss of generality. This is because when $\epsilon > 0.5$, the demon can simply use classical logic to apply a reverse mapping to the measurement outcomes (treating a measured ground state as an excited state, and vice versa) to convert the error back to $1 - \epsilon \le 0.5$.

\begin{figure*}
    \centering
\includegraphics[width=1\linewidth]{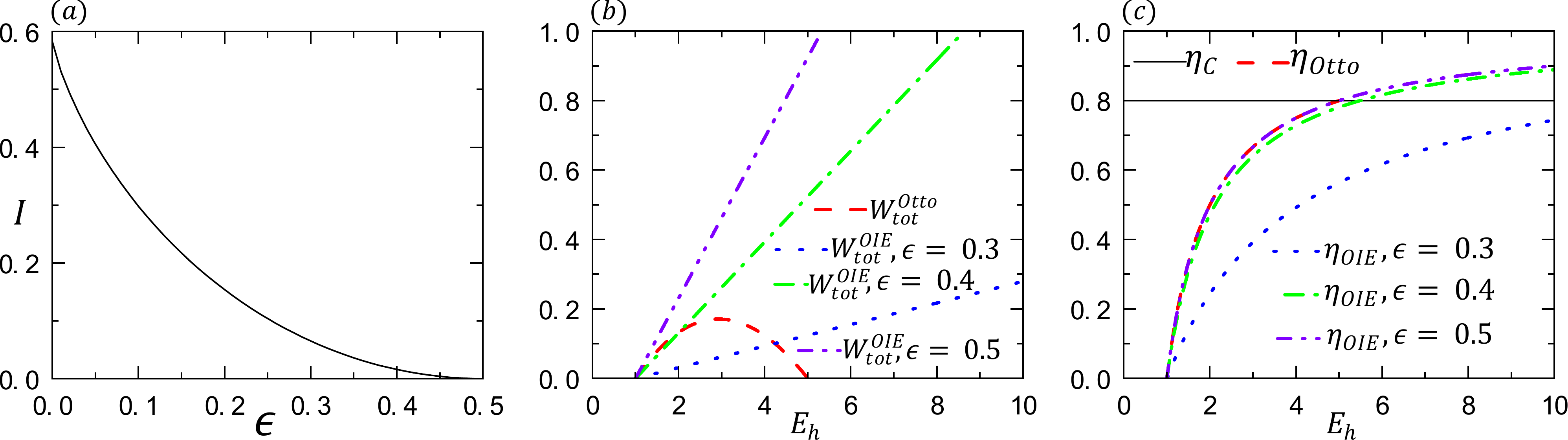}
    \caption{(a) The mutual information $I$ as a function of the measurement error $\epsilon$. (b) and (c) the performance parameters (work and efficiency) of  the standard  Otto engine and the OIE as functions of the energy gap $E_h$ with given measurement error. 
   The parameters are $E_c=1$, $\beta_c=1$, and $\beta_h=0.2$.}
    \label{Itwo}
\end{figure*}

After the measurement, the probabilities of the demon's memory state being $y=e$ and $y=g$ are 
$p(y=e)=p(y=e|x_A=e) p_c^e+p(y=e|x_A=g)p_c^g=(1-\epsilon)p_c^e+\epsilon p_c^g$, and $p (y=g)=p(y=g|x_A=e)p_c^e+p(y=g|x_A=g)p_c^g=\epsilon p_c^e+(1-\epsilon)p_c^g$, respectively. Based on this, the information obtained by the demon from the system can be determined
\begin{equation}\label{IO}
I=\sum_{x_A,y}p(y|x_A)p(x_A)\ln \frac{p(y|x_A)}{p(y)}=S_Y-S_\epsilon,
\end{equation}
where $S_Y=-p(y=e)\ln p(y=e)-p(y=g)\ln p(y=g)$ and 
$S_\epsilon=-\epsilon\ln \epsilon-(1-\epsilon)\ln (1-\epsilon)$  represent the demon's uncertainty after the measurement and the demon's uncertainty given the state of the system, respectively.
To determine the relationship between information and measurement error, taking the derivative of $I$ with respect to $\epsilon$ yields 
$I^{'}=dI/d\epsilon= 2\mathrm{arctanh}(2\epsilon-1)+(p_c^g-p_c^e)\ln[(\epsilon p_c^e+p_c^g-\epsilon p_c^g)/(p_c^e-\epsilon p_c^e+\epsilon p_c^g )]$.
Then, by taking the derivative of $I^{'}$ with respect to $\epsilon$, we can obtain $I^{''}=dI'/d\epsilon= p_c^g p_c^e/[(1-\epsilon)\epsilon p(y=g)p(y=e)]>0$, indicating $I^{'}$ increases as  $\epsilon$ increases.
Because $I^{'}=0$ when  $\epsilon=0.5$, we have $I^{'}<0$ in the regime $0\leq \epsilon<0.5$.  Thus, the information obtained by the demon  decreases as the measurement error increases, and reaches the minimum $I=0$ when $\epsilon=0.5$, as shown in Fig. \ref{Itwo}(a). At this time, the  demon cannot obtain system information, and is called the  blind demon. According to Landauer's principle, the energy required to erase the memory of the blind demon can be zero.

The demon then applies the following feedback control to the system based on the measurement outcome: When the measurement outcome is $y=g$, the demon does nothing, leaving the system state unchanged. The work  performed by the demon on the system in this case is zero. However, when the measurement outcome is $y=e$, the demon flips the state of the system: if the system is in the excited state, the demon pulls it down to the ground state, and the work done by the demon is $-E_h$. Conversely, if the system is in the ground state, the demon pushes it up to the excited state, and the work injected by the demon is $E_h$. consequently, during this control process, the average work done by the demon on the system is:
\begin{eqnarray}\label{wd}
 W_d&=&E_h [p(y=e|x_A=g)p_c^g-p(y=e|x_A=e)p_c^e]\nonumber\\
 &=&E_h (p_d^e-p_c^e).    
\end{eqnarray}  
Here, $p_d^e=p(y=g|x_A=e)p_c^e+p(y=e|x_A=g)p_c^g=\epsilon$ represents the probability of the system being in the excited state after the control, while the probability of the system being in the ground state is $1-\epsilon$. Both of the excited and ground probabilities are independent $E_h$ and determined by the measurement error $\epsilon$. Thus, the demon 
 successfully decouples the energy gap from the occupation probabilities at the end of the isochoric process. Based on this,  the energy gap can increase continuously without suppressing the probability. As a result, the energy input to the system is no longer restricted, which fundamentally solves the bottleneck of limited work output in the standard Otto engines. Finally, from Eq. (\ref{wd}),  the condition for the demon to perform positive work on the system is $\epsilon>p_c^e$. 

Next, the system undergoes a standard adiabatic expansion process. According to the adiabatic expansion of the Otto engine, the work done by the system during this process equals the change in its internal energy $W_{hc}^{OIE}=p_d^e (E_h-E_c)$.

Finally, the system undergoes an isochoric cooling process to return to its initial state, accompanied by  the heat exchange  $Q_c^{OIE}$ with the cold reservoir.

After the OIE completes one cycle, the total work produced by the system reads 

\begin{align}\label{wOIE}
    W_{tot}^{OIE}&=W_{ch}^{Otto}+W_{hc}^{OIE}=
    (E_h-E_c)(\epsilon-p_c^e)\nonumber\\
&=W_{tot}^{Otto}+(E_h-E_c)(\epsilon-p_h^e)
\end{align}
From this equation,  when $\epsilon>p_h^e$, the output work of the OIE will go beyond the output work of the corresponding standard Otto engine. 
Furthermore, the work $W_{tot}^{OIE}$ increases as $E_h$ increases,  which can be mathematically expressed as $\lim_{E_h\to \infty}W_{tot}^{OIE}=\infty$  unlike the output work of the corresponding Otto engine being restricted by an upper bound.

The efficiency of the OIE is then defined as the extracted work divided by the sum of the energy input to the system and the demon's dissipation

\begin{equation}\label{etaOIE}
    \eta_{OIE}=\frac{W_{tot}^{OIE}}{(W_d+I/\beta_c)}=\frac{\eta_{Otto}}{1+I/(\beta_c W_d)}.
\end{equation}
Here, we have assumed that the demon interacts only with the cold reservoir during the measurement and memory reset processes, and that all these processes are reversible. Therefore, $I/\beta_c$ represents the demon's dissipation \cite{Sagawa09}. 
In fact, if the demon is treated as a work source or a non-equilibrium thermal reservoir, $W_d + I/\beta_c$ represents the sum of the energy injected into the system by this source and the cost required to maintain it, that is, the total energetic cost paid by the source to drive the system.

 Obviously, the efficiency of the OIE will not exceed the standard Otto efficiency due to $I,W_d>0$. However, because $I$ decreases and  $W_d$ increases as $\epsilon$ increases, the efficiency of the OIE increases as the measurement error increases  and reaches its maximum $\eta_{OIE}=\eta_{Otto}$ when the blind demon emerges, namely at $\epsilon=0.5$. On the other hand, $W_{tot}^{OIE}$ also increases with the measurement error, reaching its maximum when $\epsilon=0.5$. Therefore, when the demon is completely blind, the output work and efficiency of the OIE can reach their maximum values. Furthermore, since $\eta_{Otto}$ is a monotonically increasing function of $E_h$, when the demon is blind, as $E_h\to \infty$, we have  $W_{tot}^{OIE}\to \infty, \eta_{OIE}\to 1$. Consequently, the blind demon  allows the OIE to achieve unbounded output work and perfect efficiency simultaneously, even at finite temperatures.

Although a similar effect can be achieved in the high-temperature limit, namely $\beta_h\to \infty$, our OIE still possesses the following advantages:

(i) Our OIE can be realized at any finite temperature, without the need to approach the high-temperature limit.

(ii) At the  end of the standard Otto engine'   isochoric heating process, the system  obeys the Boltzmann distribution $p_h^e  =1/[1 +\exp(E_h \beta_h)]$. This means that if we want to inject more heat in to the system by increasing $E_h$, we must simultaneously increase $1/\beta_h$ at a faster rate. Even in the high-temperature limit, when the energy gap $E_h$ is made sufficiently large $E_h\beta_h>>0$, $p_h^e$ will still decrease rapidly, leading to a reduction in the heat exchange $Q_h^{Otto}$. Therefore, the heat injection capacity of the thermal reservoir is strictly anchored by  competitive relationship between probability and energy gap. However, the blind demon can  sever the connection between the energy gap and the probability distribution, allowing the engine to bypass thermal exponential suppression, and  achieving unbounded work extraction.

(iii) From the expression for the excited-state probability, it can be seen that to achieve the effect of the high-temperature limit in reality, either $E_h\to 0$ or $\beta_h\to 0$. The former leads to $W_{tot}^{Otto}\to 0$. For latter, heat will inevitably be released to degrees of freedom outside the system, which leads to irreversible entropy production. In addition, for $1/\beta_h$ to be very large, a massive amount of heat must inevitably be injected into the system. As the number of cycles increases, this will cause the temperature of the thermal reservoir to decrease, leading the machine to operate unstably. In contrast,  for the blind demon,  the cost of erasing the demon's memory is  zero. This means that the  OIE not only circumvents the irreversible entropy production caused by the thermal reservoir but also requires zero information-theoretic cost, allowing the machine to run steadily all the time. 

(iv) Achieving the high-temperature limit through system-reservoir interaction requires the system to reach thermal equilibrium with the hot reservoir. However, this process often requires a thermalization time that is much longer than the system's relaxation time. In contrast, our blind demon can be implemented simply by applying a $\pi$ pulse (a flip operation) to the qubit with a probability of 0.5, which can be can  completed instantly.

\textit{Numerical Analysis.}
In Figs. \ref{Itwo} (b) and (c), we plot the performance parameters of the two-level Otto engine and the OIE as functions of the energy gap $E_h$. In Fig. (b),  the output work of the standard Otto engine first increases and then decreases as $E_h$ increases. Thus, it is a finite value at any given temperature. The reason for this variation trend with respect $E_h$ is as follows. Taking the derivative of $W_{tot}^{Otto}$ with respect to $E_h$ yields
$W_{tot}^{Otto^{'}}=p_h^e-p_c^e-\beta_h\exp(\beta_hE_h)(E_h-E_c)(p_h^e)^2$.
Because when $E_h=E_c$, $W_{tot}^{Otto^{'}}=p_h^e-p_c^e>0$, and when $E_h=\beta_cE_c/\beta_h$, $W_{tot}^{Otto^{'}}=-\beta_h\exp(\beta_cE_c)E_c(\beta_c/\beta_h-1)(p_c^e)^2<0$. Therefore, there is a zero point in the positive work regime. Setting $W_{tot}^{Otto^{'}}=0$, we can obtain
$\beta_h (E_h-E_c )=F=[(p_c^ep_h^e)^{-1}-(p_h^e)^{-2}]p_c^e\exp(-\beta_hE_h)$.
Taking the derivative of $F$ with respect to $E_h$ yields $F^{'}=-\beta_h\exp(-\beta_hE_h)[\exp(\beta_cE_c)+\exp(2\beta_hE_h)]p_c^e<0$, indicating $F$ decreases as $E_h$ increases. Because $\beta_h (E_h-E_c )$ is a monotonically increasing function of $E_h$, $W_{tot}^{Otto^{'}}$ has an unique zero point within the positive work regime.  Thus $W_{tot}^{Otto}$ first increases and then decreases with $E_h$ rising. However, as shown in this figure, the output work $W_{tot}^{OIE}$  of the OIE monotonically increases with $E_h$ without any upper bound, showing the robustness of the OIE against $E_h$, where  the OIE can operate at any arbitrary energy gap $E_h>E_c$. 

Furthermore,  in this figure  for $\epsilon=0.3$ and $\epsilon=0.4$, there exists $W_{tot}^{OIE}<W_{tot}^{Otto}$, whereas when $\epsilon=0.5$, $W_{tot}^{OIE}<W_{tot}^{Otto}$ does not exist. This is because as $E_h$ varies, there is an interval for $\epsilon<p_h^e$ when $\epsilon=0.3$ and $\epsilon=0.4$, but $p_h^e$ is strictly less than 0.5  at any positive temperature. Finally, we find that as $\epsilon$ increases, $W_{tot}^{OIE}$ also increases due to  the population variation $\epsilon-p_h^e$ also increases with $\epsilon$.

In Fig. \ref{Itwo}(c), we can observe that the efficiency of the standard Otto engine is bounded by the Carnot efficiency, whereas the efficiency of the OIE is free from this restriction which approaches 1 as $E_h$ increases. Furthermore, in this figure as the measurement error increases, the efficiency of the OIE gets closer to the Otto  efficiency. This is because as $\epsilon$ increases, the demon's dissipation decreases to zero.  When the demon is blind, the efficiency of the OIE is exactly equal to the Otto efficiency.

\textit{Summary.}
General information engines are constrained by measurement precision, while traditional microscopic heat engines suffer from a fundamental trade-off: the elevation of the energy scale is counteracted by the exponential suppression of the high-energy-level occupation probability, which intrinsically locks the output work and efficiency. In this work, to address these challenges, we have constructed an Otto information engine (OIE). In this OIE, by replacing the traditional thermal reservoir  with the demon's measurement and feedback control, the system' distribution at the end of the hot isochoric stroke   is determined by the measurement precision rather than the Boltzmann distribution, thereby achieving a complete decoupling of the energy scale and the occupation probability. Based on this, we demonstrate that when the demon is  blind where it can't obtain the system information, and the  dissipation vanishes, the OIE's output work and efficiency increase with the energy gap,  breaking through the  upper limits of the standard Otto engines. Furthermore, the OIE protocol proposed here is readily implementable on a single trapped $^{171}\mathrm{Yb}^+$  ion. This  platform has recently been used by Zhang et al. \cite{Zhang2025} to realize an information engine that  incorporates   measurement,  adiabatic, and thermalizing strokes, which are precisely the core steps required for the OIE. 

Our results reveal a long-neglected dimension in information thermodynamics: the absence of information, rather than its acquisition, can sometimes serve as the key to break thermodynamic bottlenecks. This  provides a theoretical foundation for constructing more robust microscopic  engines in noisy environments. Furthermore, the decoupling of the energy scale and occupation probability offers a highly viable paradigm for designing high-performance micro-nano machines.

\begin{acknowledgments}
 Y. Xiao thanks the support in part by the National Natural Science Foundation of China Grant No. NSFC 12234019.  
\end{acknowledgments}

\end{document}